%% file: main.tex
\pdfoutput=1
\documentclass[sigconf,10pt]{acmart}

\setcopyright{none}
\renewcommand\footnotetextcopyrightpermission[1]{}

\newcommand{\NAME}{GazeSwipe}

\begin{document}

\title{Circular Gaze Keyboard with LLM-Assisted Text Entry in Virtual Reality}

\author{Mingyue Tang, Chang Lu, Aiden Wefel, Joseph Torrellas, Elahe Soltanaghai}
\affiliation[obeypunctuation=true]{%
  \institution{University of Illinois Urbana-Champaign}, \country{USA}
}
\email{{mt55, changlu6, awefel2, jnt4, elahe}@illinois.edu}

\begin{abstract}
\input{sections/00-abstract}
\end{abstract}

\ccsdesc[500]{Human-centered computing~Text input}
\ccsdesc[500]{Human-centered computing~Ubiquitous and mobile computing}
\keywords{gaze typing, text entry, head-mounted displays, language models, eye tracking}

\maketitle
\pagestyle{plain}
\raggedbottom

\input{sections/01-introduction}
\input{sections/03-system}

\input{sections/05-evaluation}
\input{sections/06-discussion}

\bibliographystyle{ACM-Reference-Format}
\bibliography{references}

\end{document}

%% file: sections/00-abstract.tex
Gaze-based swipe typing offers a promising approach to silent, hands-free text entry in virtual reality, but conventional QWERTY layouts are poorly suited to imprecise, jittery gaze and lack a natural mechanism for signaling swipe boundaries. We present \NAME{}, which jointly redesigns the keyboard and decoder for gaze interaction. \NAME{} places 26 letters on 15 grouped keys arranged in a ring, which reduces visual clutter and the precision required from users. The shared keys make some words ambiguous, and a lookahead LLM decoder resolves them by keeping recent words open and revising them as later words arrive. Evaluation on 180 gaze-swiped phrases from five participants shows that an LLM decoder that looks two words ahead before confirming each word achieves 78.3\% word accuracy, 8.4 percentage points higher than a bigram baseline decoder. Our results show the potential of co-designing gaze-adaptive keyboard layouts and contextual language decoding for efficient XR text entry.

%% file: sections/01-introduction.tex
\section{Introduction}
\label{sec:intro}

Text entry is a recurring task in virtual reality (VR), from composing messages to entering search terms. Controllers and mid-air keyboards require active manual interaction, while speech exposes the text to people nearby and is vulnerable to environmental noise. Gaze therefore provides a silent, hands-free alternative on eye-tracked headsets. Prior gaze-based text-entry systems have mainly used dwell-based selection~\cite{mutasim2025dwell} or adapted swipe typing to QWERTY layouts~\cite{kurauchi2016eyeswipe,cui2023glancewriter,mansour2023amswipe,hu2024skimr,li2026sweyepinch}. Swiping is attractive because it replaces repeated discrete selections with a continuous gesture, but the properties that make it effective for touch do not transfer directly to gaze. On a touchscreen, physical contact and proprioception help stabilize the finger as it moves across closely spaced keys. With gaze, the same trajectory is affected by natural eye jitter and gaze-estimation error, while the eyes must simultaneously locate the next letter and provide the input signal. As a result, dense QWERTY layouts impose substantially higher precision and visual-control demands for gaze. This raises a broader question: \emph{should gaze typing remain constrained by a keyboard layout inherited from touch?}

\begin{figure}[t]
  \centering
  \includegraphics[width=\columnwidth]{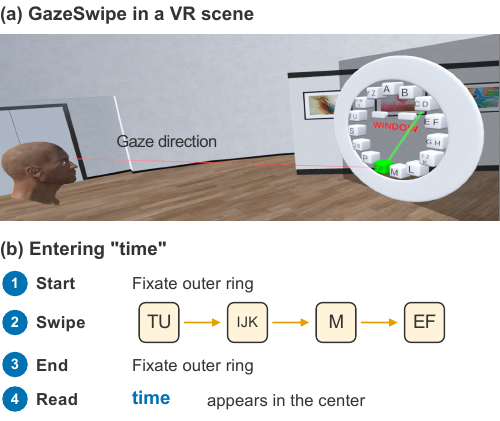}
  \caption{\NAME{} in a VR scene (a) and its word-entry interaction (b). Outer-ring fixations start and end a swipe.}
  \Description{The upper panel shows the grouped ring keyboard in a VR scene, with a gaze ray directed at it. The lower panel illustrates entering time: fixate the outer ring, look through the groups TU, IJK, M and EF, then fixate the outer ring again to end the swipe. The predicted word appears in the center.}
  \label{fig:layout}
\end{figure}

\begin{figure*}[t]
  \centering
  \includegraphics[width=\textwidth]{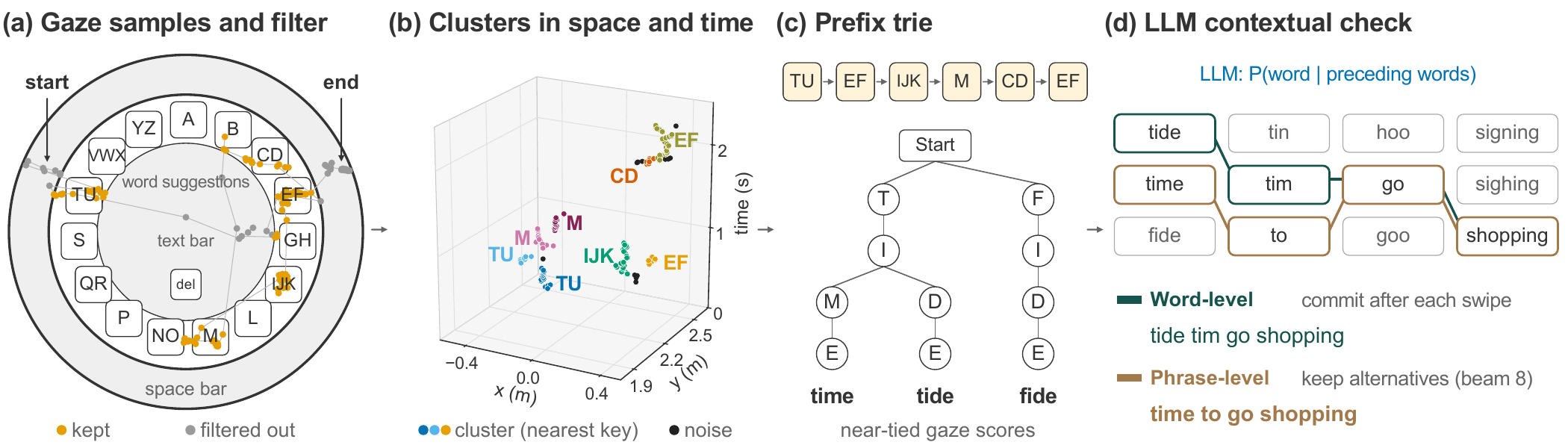}
  \caption{\NAME{} decoding: (a--c)~Gaze filtering, clustering and trie word candidates for ``time'' swipe. (d)~LLM decoding using sentence context to further disambiguate the gaze input. }
  \Description{Panels a to c follow one recorded swipe for the word time, while panel d shows decoding across the four swipes of the phrase time to go shopping. Panel a shows 167 gaze samples on the ring keyboard. The swipe starts with a fixation on the outer ring, which acts as the space bar, at the upper left and ends with another at the upper right. The center holds word suggestions, the text bar and a delete key. Samples in the center and on the space bar are filtered out. Panel b plots the kept samples in three dimensions, x, y and time; DBSCAN groups them into eight clusters, labelled with their nearest keys TU, TU, EF, IJK, M, M, CD and EF in time order, and leaves the rest as noise. Panel c shows the key order TU, EF, IJK, M, CD, EF and the prefix-trie paths to time, tide and fide, which have near-tied gaze scores. Panel d displays the top three gaze candidates of each swipe and the outputs of word-level and phrase-level decoding with an LLM. Word-level decoding commits after each swipe and outputs tide tim go shopping, while phrase-level decoding keeps alternatives and outputs time to go shopping.}
  \label{fig:overview}
\end{figure*}

Recent advances in language models create an opportunity to revisit this design choice. Traditionally, reducing the number or size of selectable targets introduces ambiguity because several letters or words may correspond to the same input. Strong contextual decoders can now absorb some of this ambiguity by using linguistic context to infer what the user intended. This suggests a different design principle for gaze input: instead of requiring the user to precisely specify every letter, we can design the keyboard around the capabilities of the eyes and shift part of the disambiguation burden to the decoder. Motivated by this idea, we introduce \NAME{}, a VR text-entry system that combines a grouped ring keyboard with context-aware gaze-swipe decoding. Inspired by prior circular and grouped text-entry interfaces~\cite{huckauf2008peyes,xu2019ringtext}, the keyboard places 26 letters on 15 larger targets. The groups are optimized over a large vocabulary to reduce ambiguity among likely word trajectories. The center provides a neutral region for viewing text and predictions, while an outer ring marks the beginning and end of each word-level swipe.
This intentional grouping trades interaction precision for decoding ambiguity, making the decoder a central part of the keyboard design. For each word-level swipe, \NAME{} first clusters gaze samples in space and time to infer the sequence of visited key groups, then searches a vocabulary trie to generate and rank candidate words. Ambiguity nevertheless remains because multiple letters share each target and gaze noise can alter the inferred trajectory. Prior gaze-swipe systems have used language context to improve decoding~\cite{cui2023glancewriter,li2026sweyepinch}, and recent work has explored LLMs for resolving ambiguity in touchscreen and gaze-based text entry~\cite{ma2025llmtyping,cai2024gazeals}. We extend this direction by using an LLM not only to rerank each swipe in context, but also to keep recent predictions open to revision as later words provide additional evidence. This lookahead decoding allows subsequent context to correct earlier ambiguous input, further shifting the precision burden from the user's gaze to the decoder.

We evaluate \NAME{} by replaying 923 recorded gaze swipes spanning 180 phrases from five participants through multiple decoders. The results show that contextual LLM decoding can recover much of the ambiguity introduced by grouped keys and gaze noise. With two-word lookahead, word accuracy reaches 78.3\%, compared with 69.9\% for a bigram decoder and 79.5\% when the entire phrase is decoded jointly. The remaining errors likely reflect participants' limited familiarity with the new grouped layout, suggesting that performance may improve with practice as users develop more stable trajectories. Importantly, contextual decoding can already compensate for part of this early input variability, reducing the need for users to produce highly precise swipes from the outset. We further evaluate the computational cost of LLM inference on-device and at the edge, showing that this decoding strategy can operate within an interactive pipeline.

%% file: sections/03-system.tex
\section{\NAME{}: Design and Decoding}
\label{sec:system}

\subsection{XR Swipe-friendly Keyboard layout}
\label{sec:system:layout}

Designing a keyboard for gaze swiping in XR requires different tradeoffs than designing one for touch. On QWERTY, gaze trajectories can cross unintended intermediate keys, while the wide rectangular layout can require larger gaze excursions or head movement when presented at a comfortable size in a headset. In a VR gaze-typing study, a QWERTY keyboard larger than the field of view caused more head movement and higher perceived physical workload than one that fit within view~\cite{rajanna2018gaze}. We therefore revisit circular keyboard designs and adapt them for whole-word gaze swiping.

Our design groups the 26 letters into 15 clockwise targets around a ring. The reduced number of larger targets lowers the spatial precision required from gaze and keeps interaction closer to the center of view, while the circular arrangement reduces intermediate-key crossings. Prior work on eye tracking in VR reports lower accuracy and precision at peripheral gaze positions~\cite{schuetz2022vive}. The letters remain in alphabetical order to make the unfamiliar layout easier to search, and the grouping is optimized to balance fewer targets against ambiguity between words sharing the same grouped-key sequence.

The ring also separates letter entry from review and word-boundary control. Letter targets surround a center region that does not contribute to letter scoring, allowing users to move through the center or inspect entered text and alternative predictions without introducing additional letters. An outer ring acts as a gaze-based space bar: a fixation on the ring starts a swipe, and a second fixation ends it (Figure~\ref{fig:overview}a). This provides an explicit hands-free mechanism for segmenting continuous gaze input into words and no timed dwell is required on individual letter keys. The completed trajectory is then decoded and the highest-ranked word is inserted, with alternative candidates displayed in the center. If necessary, the user can select an alternative or delete and re-enter the latest word.

\subsection{\NAME{} Decoding Algorithm}
\label{sec:system:decoder}

\NAME{} first converts each raw gaze trajectory into a compact sequence of likely key visits. After a swipe ends, samples inside the center region or outside the letter ring are removed, and the remaining points are clustered with DBSCAN~\cite{schubert2017dbscan}. Each gaze sample records the intersection $(x,y)$ of the gaze ray with the keyboard plane, in meters, together with its time $t$ since the swipe began. Clustering jointly considers space and time  (Figure~\ref{fig:overview}b), allowing samples from the same fixation to form a cluster while separating repeated visits to the same region at different times. This suppresses transient samples collected during eye movements and reduces the effect of gaze jitter. DBSCAN groups samples that lie within a distance of 0.07 of one another in $(x,y,t)$, corresponding to approximately $2^\circ$ of gaze or 70 ms, into clusters of at least five samples. Each cluster is represented by its mean position and scores its nearest grouped key as $e^{-d}$, where $d$ is the distance from the centroid to the key center.
The resulting sequence of key visits is decoded using a prefix trie, following the general probabilistic approach of GlanceWriter~\cite{cui2023glancewriter}. The trie stores the prototype's 19{,}400-word vocabulary as shared letter prefixes, with doubled letters stored once. Because each grouped key may represent multiple letters, every compatible letter branch is propagated through the trie, while observed key visits that are not needed for a candidate may be skipped. A word therefore remains valid as long as its required keys appear in the observed sequence in order. Each trie node retains the highest key score it receives, and a word's gaze score is the sum of the scores along its path. As in GlanceWriter~\cite{cui2023glancewriter}, a candidate is dropped if the swipe continues more than 2\,s past its last letter. The ten highest-scoring words are retained after each swipe and their gaze scores are normalized to sum to one.

Figure~\ref{fig:overview}c illustrates this process for a swipe intended as ``time.'' The observed clusters visit TU, EF, IJK, M, CD, and EF in order. ``Time'' follows TU, IJK, M, and EF, while ``tide'' and ``fide'' follow other ordered subsets of the same visits. Because these alternatives are all spatially consistent with the observed trajectory, they can receive similar gaze scores. This ambiguity arises both from deliberately grouping letters and from uncertainty in the measured gaze path, and therefore cannot always be resolved from gaze evidence alone.

We address this remaining ambiguity by using an LLM to incorporate sentence context when reranking the candidate words. The decoder combines each candidate's normalized gaze score $g(c)$ with its contextual probability $P(c\mid h)$ after preceding words $h$, using $(1-\lambda)\log g(c)+\lambda\log P(c\mid h)$, where $\lambda$ is a tuned weight. The LLM reranks this short list rather than decoding gaze directly. Because it operates only on text, a pretrained model can be used without retraining, while restricting inference to a small candidate set limits computation per swipe. Since an LLM may split a word into multiple tokens, the language score is the sum of its token log probabilities. The decoder also retains up to eight candidate phrase sequences, enabling \emph{lookahead decoding} in which later words can revise earlier predictions before they are finalized. For example, an ambiguous swipe may initially favor ``tide'' while retaining ``time'' as an alternative; after subsequent words such as ``to go shopping'' arrive, the added context can promote ``time'' to the best sequence. This allows the interface to provide immediate feedback while keeping recent words provisional for a limited lookahead window. Model choice, lookahead length, and execution cost are evaluated later.

\begin{figure}
    \centering
    \includegraphics[width=\linewidth]{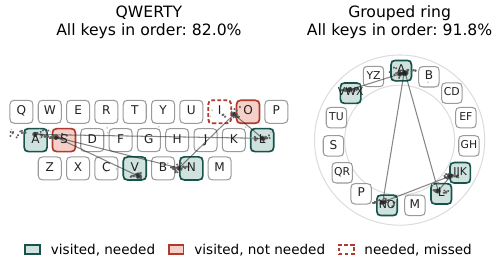}
    \captionof{figure}{Recorded gaze for ``vanilla'' from one participant. On QWERTY the path visits S and O instead of the first A and the I. Percentages count swipes whose path visits every needed key in order.}
    \Description{Two keyboards show the recorded gaze samples and clustered path of one participant swiping the word vanilla. On QWERTY the path visits V, S, N, O, L, A: S and O are not in the word and I is never visited, so the needed keys are not all visited in order. On the grouped ring the path visits VWX, A, NO, IJK, L, A and covers every needed key in order. The titles give the share of all recorded swipes that visit every needed key in order: 82.0 percent on QWERTY and 91.8 percent on the ring.}
    \label{fig:key-visits}
\end{figure}

\subsection{Layout Validation against QWERTY}
\label{sec:qwerty}

We separately test whether \NAME{} layout provides a more reliable gaze trajectory than QWERTY. Both layouts were evaluated under the same study conditions using the same phrase set, producing 1{,}491 ring and 1{,}486 QWERTY swipes. Neighboring keys are similarly spaced, about $4.5^\circ$ on the ring and $4.4^\circ$ on QWERTY, so the comparison primarily reflects the effect of grouping and layout rather than key spacing. Using the same clustering procedure described above, we check whether all keys required for the intended word appear in the observed sequence in the correct order, while allowing extra visits in between. The ring preserves the complete intended key sequence in 91.8\% of swipes, compared with 82.0\% for QWERTY. This shows that the grouped layout more reliably captures the information needed by the decoder, while the remaining ambiguity from shared keys motivates the contextual ranking described above.

\input{sections/04-traces}

%% file: sections/04-traces.tex
\section{Experimental Setup}
\label{sec:traces}
\label{sec:eval:method}

\begin{figure}
    \centering
    \includegraphics[width=\linewidth]{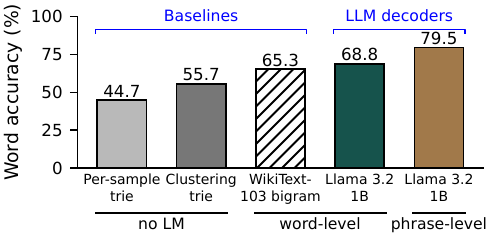}
    \captionof{figure}{Word accuracy on 923 held-out ring swipes.}
    \Description{Five vertical bars show word accuracy. The first three, labeled Baselines, are the per-sample trie without a language model at 44.7 percent, the clustering trie without a language model at 55.7 percent, and word-level decoding with a WikiText-103 bigram at 65.3 percent. The last two, labeled LLM decoders, are word-level decoding with Llama 3.2 1B at 68.8 percent and phrase-level decoding with Llama 3.2 1B at 79.5 percent.}
    \label{fig:decoder-comparison}
\end{figure}

We implemented \NAME{} in Unity on an HTC Vive Pro Eye headset connected to a desktop PC. Deletion was disabled during recording so that participants completed each swipe without correcting their gaze trajectory. The $n$-th swipe of a phrase therefore always targets its $n$-th word. We evaluate \NAME{} using recordings from seven participants collected over three to six study days. Participants entered phrases from a 100-phrase subset of MacKenzie and Soukoreff's set~\cite{mackenzie2003phrase}, producing 1{,}491 recorded ring swipes and 1{,}486 QWERTY swipes, all used in \S\ref{sec:qwerty}. For decoding, we choose decoder weights such as $\lambda$ (\S\ref{sec:system:decoder}) on two participants and hold out the other five, whose 923 ring swipes from 180 phrases are used for every decoder result in \S\ref{sec:eval}. The prototype logged gaze at 60\,Hz.

\vspace{.3em}\noindent\textbf{Keyboard Familiarity and Evaluation Metric.}
Because \NAME{} introduces a new keyboard layout, direct comparisons of text-entry speed with QWERTY would be strongly affected by participants' prior familiarity with QWERTY and their limited practice with the ring layout. Metrics such as words per minute (WPM) therefore conflate the quality of the interaction design with learning and familiarity. We instead focus on \emph{word accuracy}, asking whether the intended word can be recovered from each completed gaze swipe without requiring participants to correct their trajectory during entry.

We compare several decoder variants to isolate the contribution of each stage. \emph{Gaze-only} decoding before and after clustering measures the benefit of gaze preprocessing. A bigram language model trained on WikiText-103~\cite{merity2017wikitext} serves as the conventional language-model baseline. Our proposed decoder uses contextual Llama~3.2 1\,B~\cite{grattafiori2024llama3}. Both language models re-rank the same candidate words produced from the gaze trajectory, allowing their contextual reasoning capability to be compared directly. Our primary metric is \emph{word accuracy}, the fraction of swipes for which the final decoder output matches the intended word. We additionally report candidate recall, the fraction for which the intended word appears anywhere in the candidate list, since this establishes the upper bound for subsequent language-model re-ranking. Finally, we benchmark headset and edge execution on a fixed subset of 201 held-out swipes to quantify the latency and computational cost of contextual decoding.

%% file: sections/05-evaluation.tex
\section{Evaluation}
\label{sec:eval}

\begin{figure*}[t]
  \centering

  \begin{minipage}[t]{0.29\textwidth}
    \centering
    \includegraphics[width=\linewidth]{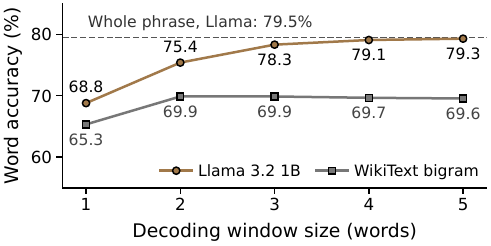}
    \captionof{figure}{Word accuracy by decoding window size.}
    \Description{With Llama 3.2 1B, word accuracy is 68.8, 75.4, 78.3, 79.1, and 79.3 percent for sliding decoding windows of one, two, three, four, and five words, respectively. With the bigram it is 65.3, 69.9, 69.9, 69.7, and 69.6 percent. Each window includes the word being confirmed. A horizontal dashed reference marks phrase-level decoding with Llama at 79.5 percent.}
    \label{fig:delay}
  \end{minipage}
  \hfill
  \begin{minipage}[t]{0.29\textwidth}
    \centering
    \includegraphics[width=\linewidth]{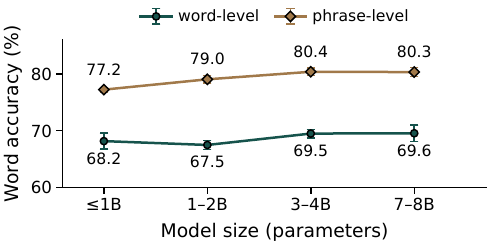}
    \captionof{figure}{Mean word accuracy of the four models in each size group, with standard-deviation error bars.}
    \Description{Two curves across four model-size groups from under one billion to eight billion parameters. Word-level accuracy stays between 67.5 and 69.6 percent, and phrase-level accuracy rises from 77.2 to about 80 percent. Error bars show between-model standard deviations within each group of four models.}
    \label{fig:families}
  \end{minipage}
  \hfill
  \begin{minipage}[t]{0.38\textwidth}
    \centering
    \includegraphics[width=\linewidth]{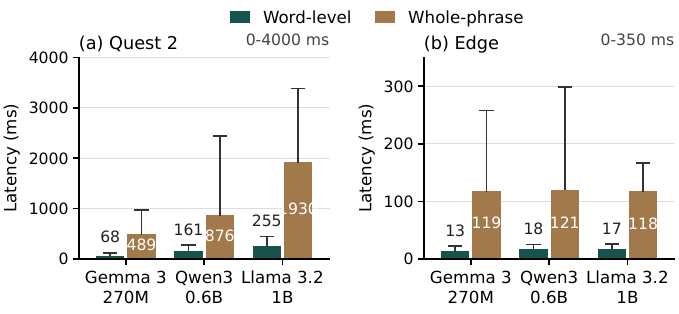}
    \captionof{figure}{Decoding latency per swipe for 4-bit (Q4\_K\_M) models. Bars show medians, and whiskers reach the 95th percentile.}
    \Description{Two side-by-side panels compare word-level and phrase-level decoding for Gemma 3 270M, Qwen3 0.6B and Llama 3.2 1B using paired bars on zero-based linear latency axes. Panel a shows Quest 2 local execution from 0 to 4000 milliseconds and panel b A6000 edge offload from 0 to 350 milliseconds. Teal bars on the left of each pair show word-level medians, and ochre bars on the right show phrase-level medians. Word-level medians on Quest 2 are 68, 161 and 255 milliseconds and on the edge 13, 18 and 17 milliseconds. Phrase-level medians on Quest 2 are 489, 876 and 1930 milliseconds and on the edge 119, 121 and 118 milliseconds. Numeric labels give medians in milliseconds, inside phrase bars and above word whiskers. Whiskers extend from each median to its 95th percentile.}
    \label{fig:deployment}
  \end{minipage}

\end{figure*}

\subsection{Decoder Accuracy and LLM Disambiguation}
\label{sec:eval:lm}
Figure~\ref{fig:decoder-comparison} compares the decoder variants on the same held-out \NAME{} swipes. We first evaluate how much the gaze-processing pipeline improves decoding before adding language context. A per-sample trie, which scores keys directly from every gaze sample as in GlanceWriter~\cite{cui2023glancewriter}, achieves 44.7\% word accuracy. Applying our clustering step before trie decoding raises accuracy to 55.7\%. The intended word appears among the ten candidates produced after clustering in 86.2\% of swipes, establishing the maximum accuracy that subsequent re-ranking can achieve with this candidate set.

We next evaluate whether language context can resolve the remaining ambiguity. In \emph{word-level decoding}, each word is finalized immediately after its swipe using only previously predicted words as context. A WikiText-103 bigram model, representative of the language model used by prior gaze-swiping systems such as GlanceWriter~\cite{cui2023glancewriter}, raises accuracy to 65.3\%. Llama~3.2 1\,B further improves accuracy to 68.8\%, 13.1 percentage points above clustering alone and 3.5 points above the bigram baseline.

Allowing later words to provide context produces a much larger gain. In \emph{phrase-level decoding}, the decoder keeps several candidate sequences active until the phrase ends, allowing later words to revise earlier predictions. Using the same candidate lists, Llama reaches 79.5\% accuracy. This result motivates the lookahead analysis in the next section, where we examine how much of this gain can be obtained without waiting for the entire phrase.

\paragraph{Grouped-key ambiguity.}
Grouping letters also introduces a small candidate-generation challenge. Letters assigned to the same key are treated as alternatives within one visit rather than as a sequence. A word containing consecutive letters mapped to the same key, such as ``not'' on the NO key, therefore requires two separate visits to that key. Such words account for 10.9\% of the held-out targets and have 85.1\% candidate recall, compared with 86.4\% for other words. Allowing one visit to support consecutive letters could remove this requirement in future implementations.

\subsection{Impact of Lookahead Window}
\label{sec:eval:delay}

\NAME{}'s phrase-level decoding shows that future words can help resolve earlier ambiguity, but waiting until the end of a phrase delays final predictions. We therefore evaluate a sliding lookahead window of $w$ words. With $w=1$, each word is finalized immediately after its own swipe. With $w=2$, it remains provisional until the next swipe arrives, and with $w=3$, until the next two swipes arrive. Once a word is finalized, it remains fixed and provides context for subsequent predictions. The ranking weight is tuned separately for each window size. Figure~\ref{fig:delay} shows that even a short lookahead captures most of the benefit of full phrase context. Llama reaches 75.4\% accuracy with a two-word window (one word of lookahead) and 78.3\% with a three-word window (two words of lookahead), compared with 68.8\% without lookahead and 79.5\% when waiting for the entire phrase. Phrase-level decoding keeps a word provisional for 2.17 later swipes on average and up to seven, whereas a three-word window confirms every word within two. Longer windows provide little additional improvement.

The benefit also comes specifically from the stronger contextual model. With a three-word window, the bigram baseline reaches 69.9\%, compared with 78.3\% for Llama, while waiting for the entire phrase leaves the bigram nearly unchanged at 69.6\%. Thus, a short LLM lookahead recovers most of the phrase-level improvement without requiring users to finish the complete phrase.

In a live interface, \NAME{} would show its best guess when a word's swipe ends, since it clusters the whole swipe first. With a three-word window, the next two swipes can still change that guess. SwEYEpinch~\cite{li2026sweyepinch} shows candidates during the swipe, but it needs a hand pinch to start and end every word, whereas \NAME{} stays hands-free.

\subsection{Impact of LLM Size and Context}
\label{sec:eval:modelsize}

We next examine whether the gains from contextual decoding require a large language model. We evaluate 16 pretrained models from seven families, ranging from 270\,M to 8\,B parameters, under both word-level and phrase-level decoding. Figure~\ref{fig:families} shows that increasing model size provides only modest gains. From the smallest to the largest model group, mean accuracy increases by 1.4 percentage points with word-level decoding and 3.1 points with phrase-level decoding. In comparison, giving the decoder future context improves accuracy by 7.5--12.6 points across all tested models. This effect is large enough that a small model with additional context can outperform a much larger model without it. Gemma~3 270\,M reaches 77.0\% accuracy with phrase-level decoding, compared with 71.9\% for Llama~3.1 8\,B with word-level decoding. These results suggest that, for \NAME{}, exploiting additional linguistic context is more important than simply increasing LLM size.

\subsection{Local and Edge Deployment}
\label{sec:eval:deployment}

Finally, we evaluate whether contextual decoding can run at interactive latency. We benchmark three compact models (Gemma~3 270\,M, Qwen3 0.6\,B, and Llama~3.2 1\,B), both locally on a Quest~2 headset and on an RTX~A6000 edge server connected over 5\,GHz Wi-Fi. For local execution, we use quantized model weights to fit within the headset's memory constraints.

Figure~\ref{fig:deployment} shows that word-level decoding is inexpensive on the headset, with 95\% of swipes completing in under 0.45\,s across the tested models. Maintaining multiple phrase hypotheses is more computationally demanding. For Llama~3.2 1\,B, median latency increases from 0.26\,s for word-level decoding to 1.93\,s for phrase-level decoding. Using the smaller Gemma~3 270\,M model reduces phrase-level latency to 0.49\,s while achieving 73.6\% accuracy on the benchmark subset, compared with 75.6\% for Llama. Offloading Llama to the edge further reduces median phrase-level latency to 0.12\,s.

Quantization substantially reduces local memory use with little accuracy loss for Gemma and Llama, making compact models practical for headset execution. Network overhead is also small relative to inference time, with a median round trip of only a few milliseconds.

More importantly, decoding latency is short relative to the user's interaction time. Consecutive swipes in our dataset are separated by a median of 2.52\,s, allowing inference to proceed while the user enters the next word. With a three-word lookahead window, a prediction remains provisional while the next two swipes are entered, so the delay before a word becomes final is dominated by the lookahead window rather than LLM execution. Thus, compact models can support local interactive decoding, while edge execution provides additional computational headroom when available.

%% file: sections/06-discussion.tex
\section{Discussion \& Future Research Directions}
\label{sec:discussion}

Our results show that contextual decoding can recover much of the ambiguity introduced by a gaze-oriented keyboard, but the current evaluation focuses on offline decoding of completed swipes. Two broader directions remain: designing an intuitive gaze-only interface in which both text and control intentions can be inferred from context, and exploring how far keyboard design can move beyond QWERTY when contextual models absorb some of the input ambiguity.

\vspace{.3em}\noindent\textbf{Toward Intuitive Gaze-Only Interaction:}
A live implementation must make both text entry and control easy to perform using gaze alone. Beyond predicting the intended word, the interface must infer when the user intends to continue typing, confirm a prediction, inspect alternatives, correct an earlier word, or finish a phrase. Requiring a separate explicit gaze gesture or dwell action for every control could reintroduce the precision and attention demands that \NAME{} is intended to reduce. An interesting direction is therefore to extend contextual inference beyond word recognition and use the recent gaze trajectory, current text, and interaction history to infer likely user intent.

\vspace{.3em}\noindent\textbf{Beyond QWERTY: Designing Keyboards for Gaze:}
More broadly, our results suggest that gaze keyboards do not need to remain constrained by layouts designed for physical typing. GazeSwipe takes one step in this direction by reducing the number of selectable targets and allowing contextual decoding to recover ambiguity introduced by grouping. The current ring, however, is only one point in a much larger design space. Future layouts could jointly optimize key size, grouping, angular movement, visual search, and decoder ambiguity instead of treating QWERTY as a fixed starting point.

XR further expands this design space because a keyboard is no longer restricted to a flat physical surface. Keys can be arranged across space and depth, dynamically reorganized, or adapted to a user's gaze behavior. Because the eyes can move rapidly between visible keys, new layouts could explicitly optimize for short and reliable gaze trajectories while using contextual models to compensate when precise letter-level selection is unnecessary. Unfamiliar layouts may initially reduce entry speed even when they produce cleaner gaze evidence. So, guided practice, progressive introduction of grouped keys, adaptive layouts, or visual cues could help users build new spatial habits without requiring them to learn an entirely new keyboard at once.